\documentclass[aps,prl,twocolumn,superscriptaddress,floatfix]{revtex4-2}
\usepackage[T1]{fontenc}\usepackage{graphicx,amsmath,amssymb}\usepackage[hidelinks]{hyperref}
\newcommand{\pb}{\bar p}\newcommand{\p}{\partial}\newcommand{\Es}{E^*}\newcommand{\s}{\bar\sigma}\newcommand{\g}{\bar g}\newcommand{\dg}{\Delta\gamma}
\begin{document}
\title{Contact of rough solids beyond the hard wall: pressure, gap and adhesion from a Burgers equation}
\author{Michele Ciavarella}\email{mciava@poliba.it}
\affiliation{Department of Mechanics, Mathematics and Management, Politecnico di Bari, Via Orabona 4, 70126 Bari, Italy}
\date{26 December 2026}
\begin{abstract}
Persson's theory of rough contact describes the local pressure by diffusion, with a separate rule for loss of contact. We show that a Burgers equation for the mean traction is the backward form of the same random process. It needs only the law of interaction and gives pressure, gap and adhesion. Without fitting, it agrees with simulations of the contact-mechanics challenge, except for the largest tensions. It explains the exponential relation of pressure and gap. With adhesion the density of compressive pressure stays finite at zero. Without adhesion the hard-wall area is overestimated.
\end{abstract}
\maketitle

Two solids touch only on a small part of their surface, because all surfaces are rough. The area of this part, the pressure on it and the gap around it control friction, adhesion, leakage and the conduction of heat and electricity. Theories based on asperities \cite{GW,BGT} neglect the interaction of the contacts. Persson \cite{P01} changed the point of view. He considered the probability density $P_p$ of the local pressure $p$, and found that it obeys a diffusion equation when roughness of smaller wavelength is added. The equation is derived for full contact, and extended to partial contact with the condition $P_p(0)=0$ \cite{MG}. The theory is simple and has been very successful, also in experiments \cite{bonn}. Simulations show, however, that points which lose contact often find it again, and that the success is partly due to a compensation of errors \cite{dapp}. The mean gap is not contained in the equation. It requires an estimate of the elastic energy with an empirical factor \cite{P07,YP}. Adhesion requires a different condition for detachment at each scale \cite{P02}.

\begin{figure}[t]\includegraphics[width=\columnwidth]{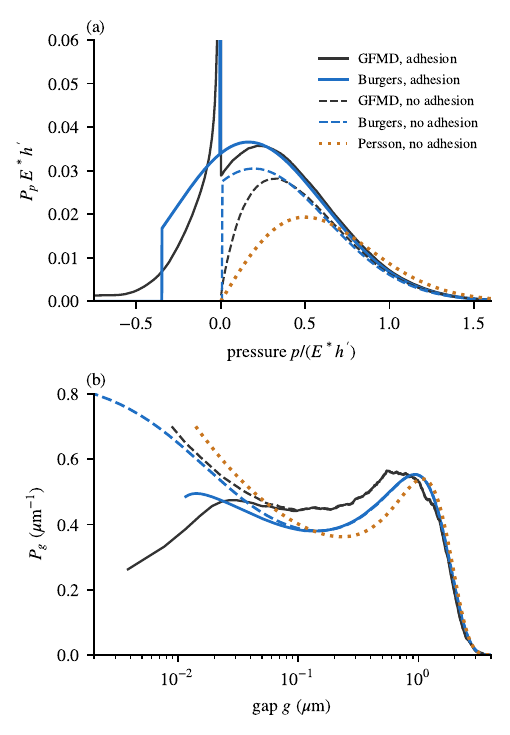}
\caption{Contact-mechanics challenge, $\pb=0.01\,\Es h'$. (a) Probability density of the pressure, compression positive. (b) Probability density of the gap. In (b) the lines have the same meaning as in (a). Black: Green's function molecular dynamics (GFMD) simulations, from the figures of Ref.~\cite{cmc}. Blue: Burgers equation. Orange: Persson. Solid lines: with adhesion; broken lines: without. Nothing is fitted.}\label{fc}\end{figure}

Here we take a different point of view. We follow the mean traction rather than the probability, as in the theory of Joe, Barber and coworkers \cite{JTB,JWB,joe}, which can be written as a Burgers equation \cite{me}. We show how this equation is related to that of Persson, and what it gives for the pressure and the gap when the hard wall is replaced by a real interaction. Figure \ref{fc} compares the Burgers predictions for pressure and gap with the contact-mechanics challenge simulations.

\emph{One process, two equations.}---A rigid surface with Gaussian roughness of rms height $h$, with wave numbers $q$ from $q_L$ to $q_1$, faces an elastic half-space of plane-strain modulus $\Es$. A wave $q$ of the solid has the compliance $a=2/(\Es q)$, with $a_L=2/(\Es q_L)$ and $a_1=2/(\Es q_1)$ for the longest and the shortest wave. The waves in an interval $da$ have height variance $2\nu|da|$. Pressure is positive in compression, $p=-\sigma$, and the nominal pressure is $\pb=-\s_L$, where the index $L$ denotes the scale $a_L$. We look at one point and add the waves, from the longest to the shortest. As $q$ increases, $da<0$. Let $g$ and $\sigma$ be the gap and the traction at the point, averaged over the waves not yet added. A new wave changes the height by a random amount $d\eta$, and the solid follows by $a\,d\sigma$, so that $dg=d\eta-a\,d\sigma$. The combination $y=g+a\sigma$ then obeys
\begin{equation}dy=\s(y,a)\,da+d\eta ,\label{sde}\end{equation}
where $\s(y,a)$ is the mean traction at scale $a$. This is a random walk, due to the roughness, with a drift due to elasticity. The new wave has zero mean and cannot change the mean traction. This condition gives
\begin{equation}\frac{\p\s}{\p a}+\s\,\frac{\p\s}{\p y}=\nu\,\frac{\p^2\s}{\p y^2},\label{bu}\end{equation}
to be solved from the shortest wave, where $\s$ is the law of interaction $\sigma(g)$ of flat surfaces, to the longest. Equation (\ref{bu}) is the backward equation of the process. The forward equation, written for the gap in Ref.~\cite{JWB}, takes for the probability density $P_\sigma$ of the traction the form
\begin{equation}\frac{\p P_\sigma}{\p V(a)}=\frac12\frac{\p^2(wP_\sigma)}{\p\sigma^2},\qquad w=\Big(a\frac{\p\s}{\p y}\Big)^2 ,\label{fp}\end{equation}
where $dV(a)=2\nu|da|/a^2$. The final value $V\equiv V(a_1)=\Es{}^2h'^2/4$ is the variance of the pressure in full contact, with $h'$ the rms slope. Persson's equation is (\ref{fp}) with $w=1$ in contact and $w=0$ when the pressure reaches zero. In terms of (\ref{bu}), it corresponds to the law $\s=y/a$ in contact and $\s=0$ out of contact at every scale. This satisfies (\ref{bu}) everywhere except at the corner between the two. The viscous term, that is the finer roughness, makes the corner round.

Equation (\ref{bu}) is not exact for a half-space. It is exact for a solid in which the waves are replaced by a hierarchy of blocks, each divided into many smaller ones, with the same compliance $a$ at each scale. The mean traction of a block is then exactly the Gaussian average over its parts at given $y$, for any law of interaction. This gives a definite meaning to its errors \cite{SM}.

\emph{Distribution of pressure.}---For a Hurst exponent $H=1/2$ the viscosity $\nu$ is constant, and the transformation of Hopf and Cole \cite{Hopf,Cole}, $\s=-2\nu\,\p\ln Z/\p y$, makes (\ref{bu}) linear. The probability density of $y$ at the shortest wave, for a mean gap $\g$ and a nominal pressure $\pb$, is
\begin{equation}P_y(y)=\frac{e^{-(y-y_L)^2/2h^2}}{\sqrt{2\pi}\,h}\;\frac{Z_1(y)}{Z_L(y_L)},\quad y_L=\g-a_L\pb ,\label{doob}\end{equation}
where $Z_1$ and $Z_L$ are $Z$ evaluated at $a_1$ and $a_L$. $Z_1$ depends only on the law of interaction, and $Z_L(y_L)$ is the normalizing denominator. The first factor is the roughness, the second the interaction. For a hard wall $Z_1$ is Gaussian in contact, and
\begin{equation}P_p(p)=\frac{C}{\sqrt{2\pi V}}\,e^{-(p-p_0)^2/2V},\quad p_0=\pb-\frac{\g}{a_L}.\label{pp}\end{equation}
for $p>0$. The integral of $P_p$ over $p>0$ is the contact fraction $A$, thus $C=A/N(p_0/\sqrt V)$, where $N$ is the integral of the standard normal density. The remaining probability $1-A$ is concentrated at $p=0$. Equation (\ref{pp}) is a Gaussian with exactly Persson's variance, multiplied by a constant. Persson takes a Gaussian of the same variance centered at $\pb$, and subtracts its mirror image centered at $-\pb$. The mirror image represents the paths that have reached zero pressure and returned. Persson eliminates them and (\ref{pp}) keeps them.

The two results differ most at zero pressure. On a half-space with a hard wall and no adhesion the pressure starts at the edge of each contact as the square root of the distance, so $P_p\propto p$, as in Persson's solution. Equation (\ref{pp}) has instead a finite limit $P_p(0^+)$, because in the hierarchical solid the last blocks are independent springs. This error increases the contact area. However, the hard wall is itself an abstraction. For any law $\sigma(g)$, and for any solid,
\begin{equation}P_\sigma(\sigma)=\sum_i\frac{P_g(g_i)}{|\sigma'(g_i)|},\qquad\sigma(g_i)=\sigma ,\label{id}\end{equation}
where $P_g$ is the probability density of the gap. Take the Lennard-Jones law $\sigma=(8\dg/3\epsilon)[(\epsilon/g)^3-(\epsilon/g)^9]$, with work of adhesion $\dg$ and equilibrium distance $\epsilon$. At $g=\epsilon$ its stiffness is $16\dg/\epsilon^2$, therefore
\begin{equation}P_p(0^+)=P_\sigma(0^-)=\frac{\epsilon^2}{16\,\dg}\,P_g(\epsilon) .\label{P0}\end{equation}
The density in the limit of zero compression is finite. In addition, the area out of contact, a delta function at $p=0$ for the hard wall, becomes a narrow peak at small tension. At the maximum tension $\sigma'=0$, and $P_\sigma$ has an inverse square-root singularity. At high pressure the repulsion becomes stiffer and stiffer, and the hard wall is recovered. The hard wall is thus the correct limit at high pressure and a singular one at zero pressure. The parameter is the ratio between the stiffness of the interface and that of the shortest wave,
\begin{equation}\beta=\frac{32\,\dg}{\Es q_1\epsilon^2}.\end{equation}
For $\dg=0.05$ J/m$^2$, $\epsilon=0.3$ nm and a shortest wavelength of 10 nm, $\beta$ is about $3\times10^4$ for a rubber of 1 MPa, 28 for a polymer of 1 GPa and 0.3 for a hard solid of 100 GPa. In the last case the hard wall is not valid at the shortest waves.

\begin{figure}[t]\includegraphics[width=\columnwidth]{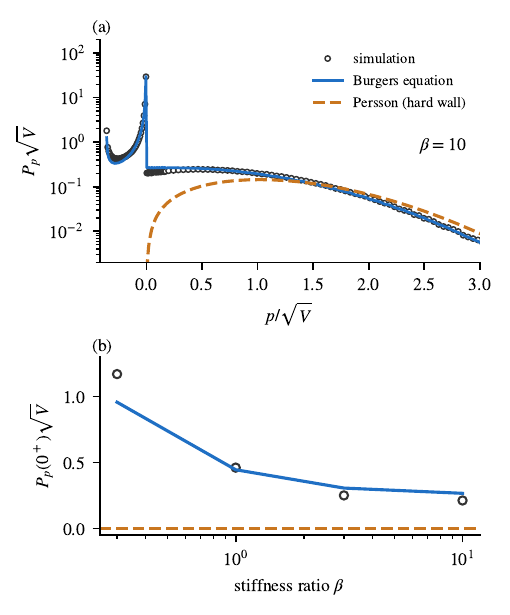}
\caption{Lennard-Jones contact, $H=1/2$, $q_1/q_L=32$, $\epsilon=0.1h$, $\pb\simeq0.32\sqrt V$. (a) Distribution of pressure for $\beta=10$. (b) Density in the limit of zero compression, $P_p(0^+)$, against the stiffness ratio. No parameter is fitted.}\label{f1}\end{figure}

We tested these results with simulations of an elastic half-space (three isotropic surfaces, $1024^2$ points, 16 points for the shortest wave, Newton and conjugate-gradient iterations). Figure \ref{f1}(a) shows that Eq.~(\ref{doob}) reproduces the distribution over several decades: the peak at small tension, the rise at the maximum tension and the Gaussian tail. The density $P_p(0^+)$ does not change if the number of points is reduced by four. The theory gives it, Fig.~\ref{f1}(b), within 3\% for $\beta=1$, 18\% below for $\beta=0.3$, and 22 and 26\% above for $\beta=3$ and 10. The area under pressure is overestimated by 3 to 7\%.

\emph{Contact-mechanics challenge.}---A severe test is the surface of the contact-mechanics challenge \cite{cmc}, with $H=0.8$, a roll-off at $5q_L$ and $q_1/q_L=10^3$. The wall is hard, with an attraction $(\gamma_0/\rho)\,e^{-g/\rho}$, where $\gamma_0$ is the work of adhesion and $\rho$ the range of the interaction, and the load is $\pb=0.01\,\Es h'$. At the shortest wave the interface is unstable, since the slope of the attraction is 15 times the stiffness $\Es q_1/2$ of the wave. We take for $Z_1$ the state of minimum energy, and solve the backward and the forward equation with a sequence of 60 bands of constant $\nu$, each with a kernel of the form (\ref{doob}) \cite{SM}. The solution takes less than a minute on one processor. The reference simulations (GFMD) used $4\times10^9$ points.

Figure \ref{fc} shows the comparison. With adhesion $P_p(0^+)$ is finite in the simulations also with a hard wall, because inside a contact the traction changes sign gradually. The height of the compressive peak agrees within 3\%, and $P_p(0^+)$ is 18\% too high. The contact area is 3.6\% of the nominal one, against 3.3\%. Adhesion increases it by 58\%, against 63\% in the simulations. Without adhesion the area is 12\% too high, and that of Persson's theory 21\% too low. The error is concentrated at the edges. The simulated tension extends to $\gamma_0/\rho$, while the theory stops at $(\Es q_1\gamma_0)^{1/2}$, the tension at which the shortest wave detaches. The density of the gap, Fig.~\ref{fc}(b), is within 15\% between 0.02 and 2 $\mu$m, and decreases at small gaps with adhesion, as in the simulations. Persson's theory has been applied to the stress distribution of this adhesive problem with coefficients adjusted to simulations \cite{WM}. Here nothing is adjusted.

\emph{Gap.}---In Persson's theory the gap follows from $\pb=-dU/d\g$, where $U$ is the elastic energy per unit nominal area. It is taken as that of full contact, reduced by the contact fraction and by an empirical correction with a parameter $\gamma_P$. In (\ref{bu}) the gap is a variable of the problem. The balance of energy is satisfied automatically, because $\s\,d\g=d(\Phi-a\s^2/2)$, with $\Phi=-2\nu\ln Z$ and $a\s^2/2$ the energy of the uniform compression included in $y$. Without adhesion, for $H=1/2$ and $q_1\gg q_L$, the relation has the parametric form
\begin{equation}\frac{\pb}{\Es q_Lh}=\frac{r}{2},\qquad\frac{\g}{h}=m+r,\qquad r=\frac{\varphi(m)}{N(m)}.\label{gap}\end{equation}
Here $m=y_L/h=(\g-a_L\pb)/h$, $\varphi$ is the standard normal density and $N(m)=\int_{-\infty}^m\varphi(x)\,dx$. The shortest wavelength does not appear, although the contact area vanishes when $q_1\to\infty$. This explains why curves simulated with different $q_1$ coincide \cite{put}. From (\ref{gap})
\begin{equation}\gamma\equiv-\frac{d(\g/h)}{d\ln\pb}=\frac{h}{\g}-r .\label{gam}\end{equation}
This quantity has a maximum of 0.49 at $\g=1.2h$, and is between 0.43 and 0.49 for $0.7h<\g<2h$. In this range the relation looks exponential, $\pb\propto\exp(-\g/\gamma h)$. This is the law proposed by Persson \cite{P07}, with $\gamma\simeq0.4$ taken from simulations. Later simulations gave 0.48 \cite{aka} and 0.48--0.53 \cite{phc}. For $H=0.8$ the numerical solution of (\ref{bu}) gives $\gamma=0.48$ for $q_1/q_L$ from 32 to 256. The exponential is therefore an intermediate regime around the maximum of (\ref{gam}). For larger gaps the pressure decays as $\exp(-\g^2/2h^2)$, as in asperity theories.

\begin{figure}[t]\includegraphics[width=\columnwidth]{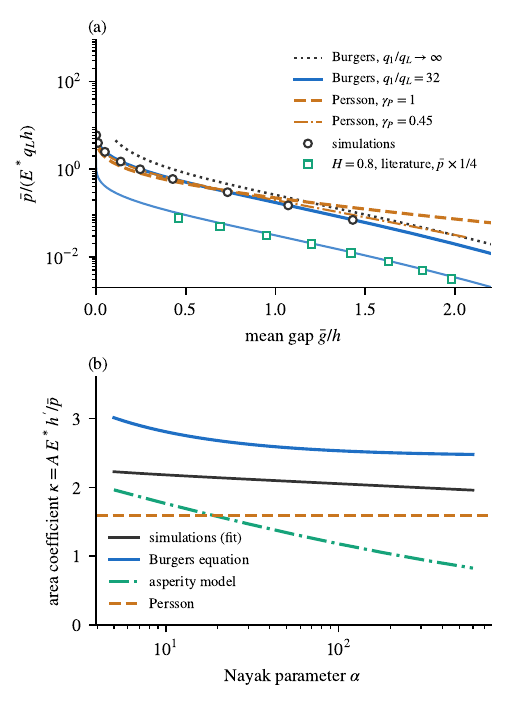}
\caption{Hard wall without adhesion. (a) Pressure against gap. Lines and circles: $H=1/2$, $q_1/q_L=32$ except for the dotted line. Persson's theory is integrated from Refs.~\cite{P07,YP}; $\gamma_P$ is the parameter of its energy correction, not the slope $\gamma$ of Eq.~(\ref{gam}). Squares: simulations for $H=0.8$, $q_1/q_L=64$, read from Ref.~\cite{put}, with the solution of Eq.~(\ref{bu}) (thin line). Only the pressures for $H=0.8$ are divided by 4, for display. (b) Dimensionless area coefficient $\kappa=A\,\Es h'/\pb$, with $A$ the contact area fraction, at $\pb=0.02\,\Es h'$. Simulations: fit given in Ref.~\cite{yas}. Burgers: $H=1/2$. Asperity model: Ref.~\cite{G06}.}\label{f2}\end{figure}

Figure \ref{f2}(a) compares the complete solution with our simulations with a hard wall and with published ones. For $H=1/2$ the gap agrees within 2.5\% at the points with $\g>0.04h$. For $H=0.8$ it agrees with Ref.~\cite{put} within 3\% for $\g>1.2h$, and is larger by up to $0.1h$ at smaller gaps. Equation (\ref{gap}) is approached slowly, and at $q_1/q_L=32$ the gap is smaller by $0.2h$.

\emph{Contact area and width of the spectrum.}---We write the contact area fraction as $A=\kappa\,\pb/(\Es h')$, where $\kappa$ is a dimensionless coefficient. Asperity theories give $\kappa=\sqrt{2\pi}$ only at vanishing load. Then $\kappa$ decreases rapidly \cite{CB}, the more the larger is the Nayak parameter $\alpha$, which measures the width of the spectrum. Persson's $\kappa=\sqrt{8/\pi}$ does not depend on $\alpha$. Accurate simulations \cite{yas} found a weak, logarithmic decrease with $\alpha$, and a correction of Persson's theory that has to depend on $\alpha$. For $H=1/2$, $\alpha=(q_1/q_L+1+q_L/q_1)/2$, and (\ref{pp}) depends on it through $\g/a_L$. Figure \ref{f2}(b) shows that the dependence is close to the simulated one: from $\alpha=17$ to 500 $\kappa$ decreases by 0.23, against 0.18 in the simulations and 0.77 in the asperity model. For a wide spectrum the dependence disappears and
\begin{equation}A=\frac{u\,N(u)}{u\,N(u)+\varphi(u)},\qquad u=\frac{\pb}{\sqrt V}.\label{A}\end{equation}
The value of $\kappa$ in Fig.~\ref{f2}(b) is, however, 23 to 26\% too high for $17\le\alpha\le500$ (21 to 32\% for $\pb/\Es h'$ between 0.005 and 0.06), and more for narrow spectra. This is the effect of the edges discussed above. For a finite spectrum it also makes $\kappa$ grow slowly, without a limit, when the load tends to zero. Persson's $\kappa$ is 19 to 26\% lower than the simulations. Experiments on glass immersed in a liquid \cite{bonn} agree with Persson's value, which is lower than that of accurate simulations of the elastic problem. The comparison depends on the shortest wavelength resolved, and a liquid film remains in the contact, so it does not yet discriminate between the theories.

\emph{Discussion.}---The two equations contain the same random process. The diffusion equation needs the rule for the loss of contact, which must be chosen separately for each type of interaction. The Burgers equation needs only the law of interaction, and gives together the traction, the gap, the area and the distribution of pressure. It describes the equilibrium: if the attraction is strong the solution has shocks, which correspond to jumps into contact \cite{me}, and the hysteresis between loading and unloading is not included. Our own simulations are limited to $H=1/2$, to one decade and a half of roughness and to $\beta\le10$; the challenge extends the test to $H=0.8$, to three decades and to an unstable interface, for one load.

The main weakness is the edge of the contact. The hierarchical solid neglects the correlation between the pressure and the position of the edge. It affects the area, and only little the load and the gap, because the edges carry a small pressure. With a real law of interaction the edge is not a singular line, and the error decreases. Whether the area of a hard wall can be corrected within the same framework is an open question. The method can be extended to other linear solids, since only $a(q)$ changes, and to other laws of interaction, such as the electrostatic attraction or a surface layer.

\begin{acknowledgments}
The author acknowledges support from the Italian Ministry of Education, University and Research (MIUR) under the program Departments of Excellence (L.232/2016) and PRIN 2022 (Prot.\ 2022Y78C3K, CUP D53C24004340006). Claude (Anthropic) was used for derivations, codes, simulations, figures and drafting. The author revised the manuscript and is solely responsible for its content.
\end{acknowledgments}

\emph{Data availability.}---The codes and the simulation data of this work are available as ancillary files of the arXiv version. The reference curves of the contact-mechanics challenge belong to the authors of Ref.~\cite{cmc}.


\begin{thebibliography}{99}
\bibitem{GW} J. A. Greenwood and J. B. P. Williamson, Contact of nominally flat surfaces, Proc. R. Soc. London A \textbf{295}, 300 (1966).
\bibitem{BGT} A. W. Bush, R. D. Gibson, and T. R. Thomas, The elastic contact of a rough surface, Wear \textbf{35}, 87 (1975).
\bibitem{P01} B. N. J. Persson, Theory of rubber friction and contact mechanics, J. Chem. Phys. \textbf{115}, 3840 (2001).
\bibitem{MG} W. Manners and J. A. Greenwood, Some observations on Persson's diffusion theory of elastic contact, Wear \textbf{261}, 600 (2006).
\bibitem{bonn} H. Terwisscha-Dekker, A. M. Brouwer, B. Weber, and D. Bonn, Elastic contact between rough surfaces: Bridging the gap between theory and experiment, J. Mech. Phys. Solids \textbf{188}, 105676 (2024).
\bibitem{dapp} W. B. Dapp, N. Prodanov, and M. H. M\"user, Systematic analysis of Persson's contact mechanics theory of randomly rough elastic surfaces, J. Phys.: Condens. Matter \textbf{26}, 355002 (2014).
\bibitem{P07} B. N. J. Persson, Relation between interfacial separation and load: A general theory of contact mechanics, Phys. Rev. Lett. \textbf{99}, 125502 (2007).
\bibitem{YP} C. Yang and B. N. J. Persson, Contact mechanics: contact area and interfacial separation from small contact to full contact, J. Phys.: Condens. Matter \textbf{20}, 215214 (2008).
\bibitem{P02} B. N. J. Persson, Adhesion between an elastic body and a randomly rough hard surface, Eur. Phys. J. E \textbf{8}, 385 (2002).
\bibitem{JTB} J. Joe, M. D. Thouless, and J. R. Barber, Effect of roughness on the adhesive tractions between contacting bodies, J. Mech. Phys. Solids \textbf{118}, 365 (2018).
\bibitem{JWB} J. Joe, A. Wang, and J. R. Barber, Load--displacement relation and gap distribution between rough surfaces: Partial differential equations approach, J. Mech. Phys. Solids \textbf{180}, 105397 (2023).
\bibitem{joe} J. Joe, Kolmogorov theory of rough surface contact, Phys. Rev. E \textbf{114}, 065502 (2026).
\bibitem{me} M. Ciavarella, Adhesion of rough surfaces and Burgers' equation: exact results, bounds and the loss of stickiness (submitted to J. Mech. Phys. Solids).
\bibitem{SM} See Supplemental Material (appended to this version) for the derivations, the numerical methods, the values of the comparisons and the check of the grid.
\bibitem{Hopf} E. Hopf, The partial differential equation $u_t+uu_x=\mu u_{xx}$, Commun. Pure Appl. Math. \textbf{3}, 201 (1950).
\bibitem{Cole} J. D. Cole, On a quasi-linear parabolic equation occurring in aerodynamics, Q. Appl. Math. \textbf{9}, 225 (1951).
\bibitem{cmc} M. H. M\"user \emph{et al.}, Meeting the contact-mechanics challenge, Tribol. Lett. \textbf{65}, 118 (2017).
\bibitem{WM} A. Wang and M. H. M\"user, Gauging Persson theory on adhesion, Tribol. Lett. \textbf{65}, 103 (2017).
\bibitem{put} C. Putignano, L. Afferrante, G. Carbone, and G. Demelio, The influence of the statistical properties of self-affine surfaces in elastic contacts: A numerical investigation, J. Mech. Phys. Solids \textbf{60}, 973 (2012).
\bibitem{aka} S. Akarapu, T. Sharp, and M. O. Robbins, Stiffness of contacts between rough surfaces, Phys. Rev. Lett. \textbf{106}, 204301 (2011).
\bibitem{phc} A. Papangelo, N. Hoffmann, and M. Ciavarella, Load-separation curves for the contact of self-affine rough surfaces, Sci. Rep. \textbf{7}, 6900 (2017).
\bibitem{yas} V. A. Yastrebov, G. Anciaux, and J.-F. Molinari, The role of the roughness spectral breadth in elastic contact of rough surfaces, J. Mech. Phys. Solids \textbf{107}, 469 (2017); \textbf{158}, 104269(E) (2022).
\bibitem{G06} J. A. Greenwood, A simplified elliptic model of rough surface contact, Wear \textbf{261}, 191 (2006).
\bibitem{CB} G. Carbone and F. Bottiglione, Asperity contact theories: Do they predict linearity between contact area and load?, J. Mech. Phys. Solids \textbf{56}, 2555 (2008).
\end{thebibliography}
\end{document}


\title{Supplemental Material for ``Contact of rough solids beyond the hard wall: pressure, gap and adhesion from a Burgers equation''}
\author{Michele Ciavarella}\affiliation{Department of Mechanics, Mathematics and Management, Politecnico di Bari, Via Orabona 4, 70126 Bari, Italy}
\maketitle
The notation is that of the Letter: pressure is positive in compression, $p=-\sigma$, and $P_\sigma$, $P_p$ and $P_y$ are the probability densities of $\sigma$, $p$ and $y$. $N$ is the normal distribution function, $\varphi$ its density, $a=2/(\Es q)$, $a_L$ and $a_1$ are the values at $q_L$ and $q_1$, and $b=q_L/q_1$.

\section{Backward and forward equations}
When the waves are added from the longest to the shortest, $a$ decreases. With $dt=-da>0$ the process of the Letter is $dy=-\s\,dt+d\eta$, with $\langle d\eta^2\rangle=2\nu\,dt$. For any function $f(y,a)$ the mean change is
\begin{equation}\langle df\rangle=\Big(-\frac{\p f}{\p a}-\s\,\frac{\p f}{\p y}+\nu\,\frac{\p^2f}{\p y^2}\Big)dt .\end{equation}
The mean traction of a region does not change if a wave of zero mean is added inside it. Therefore $\langle d\s\rangle=0$, which is the Burgers equation. The remaining change is $d\s=(\p\s/\p y)\,d\eta$, of variance $(\p\s/\p y)^2\,2\nu\,dt=w\,dV(a)$, with $w=(a\,\p\s/\p y)^2$ and $dV(a)=2\nu|da|/a^2$. The probability density of the traction then obeys $\p P_\sigma/\p V(a)=\frac12\p^2(wP_\sigma)/\p\sigma^2$. In the following $V\equiv V(a_1)$.

\emph{Balance of energy.} Let $\s=\p\Phi/\p y$. From $\g=y-a\s$ one has $\s\,d\g=d\Phi-a\s\,d\s=d(\Phi-a\s^2/2)$. The function $\Phi-a\s^2/2$ is thus the energy per unit area whose derivative with respect to the mean gap is the mean traction. The relation used by Persson to obtain the gap is satisfied identically.

\section{The hierarchical solid}
Each block of level $n-1$ contains $M$ blocks of level $n$. Let $\sigma_n$ be the mean traction on a block of level $n$, and let the displacement be $u=\sum_na_n(\sigma_n-\sigma_{n-1})$. The height of the rigid surface is the sum of independent Gaussian variables $\eta_n$, constant on the blocks of level $n$, with variance $v_n$. The mean gap of a block of level $n$ is $g_n=g_{n-1}+\eta_n-a_n(\sigma_n-\sigma_{n-1})$, that is
\begin{equation}g_n+a_n\sigma_n=(g_{n-1}+a_n\sigma_{n-1})+\eta_n .\end{equation}
By definition $\sigma_{n-1}$ is the mean of $\sigma_n$ over the $M$ blocks. For $M\to\infty$ it is the Gaussian average of $\sigma_n(g_n+a_n\sigma_n)$ at given $g_{n-1}+a_n\sigma_{n-1}$. For levels infinitely close this is the Burgers equation. The only input is the local law at the last level, which is arbitrary.

Direct solution for a hard wall with 5 levels and $M=16$ (about $10^6$ points, $b=1/32$, $H=1/2$): the contact fraction is 0.1418 and 0.5357 for $\pb=0.3$ and $1.5\,\Es q_Lh$. The averages for 5 levels give 0.1403 and 0.5358, and for infinite levels 0.1344 and 0.5241.

\section{Closed form for $H=1/2$}
For an isotropic surface with $H=1/2$ the height variance per unit of $a$ is constant, $2\nu=h^2/(a_L-a_1)$. The transformation $\s=-2\nu\,\p\ln Z/\p y$ gives $\p Z/\p a=\nu\,\p^2Z/\p y^2$. The transition probability of the process is the Gaussian of variance $h^2$ multiplied by $Z_1(y)/Z_L(y_L)$, which is Eq.~(4) of the Letter.

For a hard wall with adhesion of zero range and work $\dg$, contact occurs for $y<\sqrt{2a_1\dg}$, where $Z_1=\exp[(\dg-y^2/2a_1)/2\nu]$, and $Z_1=1$ elsewhere. With $u=p_0/\sqrt V$, $t=2[\dg/(\Es q_Lh^2)]^{1/2}$ and $V=h^2/(a_L^2b)$ the complete solution is
\begin{align}
1/C&=N(u+t)+b^{-1/2}\exp\!\big[(1-b)(u^2/2b-t^2/2)\big]\,N\!\big(-u/\sqrt b-t\sqrt b\big),\\
A&=C\,N(u+t),\qquad \pb/\sqrt V=C\,[u\,N(u+t)+\varphi(u+t)],\qquad \g/h=(\pb/\sqrt V-u)/\sqrt b ,
\end{align}
and $P_p(p)=C\,\varphi[(p-p_0)/\sqrt V]/\sqrt V$ for $p>-(\Es q_1\dg)^{1/2}$.

\emph{Wide spectrum, no adhesion.} (i) If $u$ is fixed and $b\to0$, the second term of $1/C$ tends to $\varphi(u)/u$. Then $p_0\to\pb$ and $A=uN(u)/[uN(u)+\varphi(u)]$. (ii) If the gap is of the order of $h$ the load is of the order of $\Es q_Lh$, and $u=O(\sqrt b)$. With $m=-u/\sqrt b$ fixed, $C\to\sqrt b\,\sqrt{2\pi}\,\varphi(m)/N(m)$. This $m$ is $y_L/h$. Then $\pb/\sqrt V\to\sqrt b\,r$ with $r=\varphi(m)/N(m)$. As $\sqrt{Vb}=\Es q_Lh/2$, this gives Eq.~(9) of the Letter. From $dr/dm=-r(m+r)$ one obtains $\gamma=h/\g-r$.

\emph{Paths that return.} For $p_0>0$ the density $C\,G(p-p_0)$, with $G$ the Gaussian of variance $V$, is $C\{[G(p-p_0)-G(p+p_0)]+G(p+p_0)\}$. The first term is Persson's solution for the load $p_0$. The second is, by the reflection principle, the density of the paths that have touched zero and are again in contact.

\section{General spectrum and the contact-mechanics challenge}
The spectrum is divided into bands with constant $\nu$ in each. The backward equation is solved exactly in each band,
\begin{equation}Z(y)=\int\frac{e^{-(y'-y)^2/2v}}{\sqrt{2\pi v}}\,e^{-\Phi(y')/2\nu}\,dy',\qquad \Phi\leftarrow-2\nu\ln Z,\end{equation}
from the shortest to the longest wave. The probability is then propagated in the opposite direction with the kernel $e^{-(y'-y)^2/2v}\,e^{-\Phi(y')/2\nu}/[\sqrt{2\pi v}\,Z(y)]$ of each band. We used a grid of 4449 points in $y$, finer near $y=0$. With 30, 60 and 100 bands the contact fraction is 0.0357, 0.0358 and 0.0358.

At the shortest wave the law is a hard wall with the attraction $(\gamma_0/\rho)e^{-g/\rho}$. The initial potential is the state of minimum energy,
\begin{equation}\Phi_1(y)=\min_{g\ge0}\Big[-\gamma_0e^{-g/\rho}+\frac{(y-g)^2}{2a_1}\Big].\end{equation}
In units of the side $L$ of the surface and of $\Es h'$ the parameters are $\gamma_0=2\times10^{-5}$, $\rho=2.071\times10^{-5}$, $q_L=2\pi/L$, roll-off at $5q_L$, $q_1=10^3q_L$, $H=0.8$, $h'=1$ and $\pb=0.01$. The theory uses the mean spectrum, which has $h=0.777\ \mu$m, while the simulated surface has 0.762 $\mu$m. The reference curves were read from the vector graphics of the published figures. Their integrals give a load of 0.0108 with adhesion (points in contact only) and 0.0100 without.

\begin{table}[h]\caption{Contact-mechanics challenge at $\pb=0.01\,\Es h'$. $P_p$ in units of $1/\Es h'$. The values with adhesion refer to the points in contact.}
\begin{ruledtabular}\begin{tabular}{lccc}
 & GFMD & Burgers & Persson\\\hline
contact fraction, with adhesion & 0.0330 & 0.0358 & \\
contact fraction, no adhesion & 0.0202 & 0.0226 & 0.0160\\
compressive peak of $P_p$, with adhesion & 0.0357 & 0.0366 & \\
$P_p(0^+)$, with adhesion & 0.029 & 0.034 & \\
$P_p(0.5)$, with / without adhesion & 0.028 / 0.024 & 0.028 / 0.024 & -- / 0.019\\
$P_p(1)$, with / without adhesion & 0.0071 / 0.0063 & 0.0067 / 0.0060 & -- / 0.0086\\
\end{tabular}\end{ruledtabular}\end{table}

\section{Simulations}
\emph{Hard wall.} Periodic isotropic surfaces with $H=1/2$ and $q_1/q_L=32$, with $q_L$ equal to two wavelengths per side and $1024^2$ points, were solved with a conjugate-gradient method and fast Fourier transforms (four surfaces). The surfaces were scaled to the rms slope of the theory. With a grid of $512^2$ points the area at light load increases by 4\%, and at the highest loads by less than 1\%.

\emph{Lennard-Jones law.} The energy is minimised with respect to the displacement at given mean gap, with Newton iterations and preconditioned conjugate gradients, starting from the hard-wall solution. For $g<0.6\epsilon$ the law is continued linearly; for $\beta=0.3$ this concerns 0.5\% of the points, for $\beta\ge1$ none. The residual traction is below $10^{-6}\,\Es q_Lh$. The law of the theory is single valued in $y$ if $\beta<12.8$. The density $P_p(0^+)$ is obtained from the points with $0.97\epsilon<g<1.03\epsilon$.

\begin{table}[h]\caption{Lennard-Jones contact, $H=1/2$, $q_1/q_L=32$, $\epsilon=0.1h$, mean of three surfaces. Pressure in units of $\Es q_Lh$. $A$ is the fraction with $p>0$.}
\begin{ruledtabular}\begin{tabular}{ccccccccc}
$\beta$ & $\pb$ & $\g/h$ sim. & $\g/h$ theory & $A$ sim. & $A$ theory & $P_p(0^+)$ sim. & $P_p(0^+)$ theory\\\hline
0.3 & 0.910 & 0.344 & 0.338 & 0.372 & 0.400 & 0.413 & 0.338\\
1 & 0.926 & 0.344 & 0.349 & 0.367 & 0.389 & 0.163 & 0.157\\
3 & 0.926 & 0.344 & 0.349 & 0.367 & 0.389 & 0.089 & 0.108\\
10 & 0.871 & 0.344 & 0.350 & 0.380 & 0.391 & 0.075 & 0.094\\
\end{tabular}\end{ruledtabular}\end{table}

\emph{Effect of the grid on $P_p(0^+)$.} For $\beta=10$, $\epsilon=0.1h$ and two surfaces, $512^2$ and $1024^2$ points give 0.078 and 0.076, and 0.076 and 0.075. For $\beta=1$, $\epsilon=0.2h$ they give 0.156 and 0.155, and 0.154 and 0.154. For a hard wall without adhesion $P_p(0^+)$ decreases instead at each refinement: with $q_1/q_L=16$ and 8, 16, 32 and 64 points per shortest wavelength $P_p(0^+)\sqrt V=0.17$, 0.13, 0.09 and 0.07.

\section{Mean gap and contact area}
\begin{table}[h]\caption{Hard wall without adhesion, $H=1/2$, $q_1/q_L=32$. Areas are not corrected for the grid.}
\begin{ruledtabular}\begin{tabular}{ccccccc}
$\pb/(\Es q_Lh)$ & $\g/h$ sim. & $\g/h$ Burgers & $\g/h$ Persson, $\gamma_P=0.45$ & $A$ sim. & $A$ Burgers & $A$ Persson\\\hline
0.07 & 1.431 & 1.435 & 1.574 & 0.029 & 0.034 & 0.020\\
0.3 & 0.733 & 0.735 & 0.773 & 0.114 & 0.134 & 0.085\\
1 & 0.246 & 0.249 & 0.235 & 0.343 & 0.384 & 0.276\\
2.5 & 0.050 & 0.051 & 0.041 & 0.692 & 0.730 & 0.623\\
\end{tabular}\end{ruledtabular}\end{table}
Persson's gap is $\g=\int_{\pb}^\infty(dU/dp')\,dp'/p'$, with $U=\frac12\int_0^Va(v)\,S\,A(p',v)\,dv$, $A=\mathrm{erf}(p'/\sqrt{2v})$ and $S=\gamma_P+(1-\gamma_P)A^2$.

At light load and finite $b$, $u\to-\infty$ and $A\sqrt V/\pb\simeq|u|$. The ratio $\kappa=2A\sqrt V/\pb$ therefore grows without limit, as the square root of the logarithm of the load. For $\alpha=17$ it is 2.9 at $A=1\%$ and 3.3 at $A=0.01\%$. The value $\sqrt{2\pi}$ is found only if $b\to0$ first.